\documentclass[aps,preprint,superscriptaddress,12pt]{revtex4-2}
\usepackage{graphicx}
\usepackage{amsmath}
\usepackage{amssymb}
\usepackage{hyperref}
\usepackage{xcolor}
\usepackage[normalem]{ulem}
\usepackage{float}

\newcommand{\im}{{\rm i}}

\begin{document}


\title{A circular probe of nanomechanical nonlinearity}
 
\author{Joel Moser}
\email{Joel.Moser@icfo.eu}
\affiliation{ICFO, Institut de Ciencies Fotoniques, Mediterranean Technology Park, 08860 Castelldefels, Barcelona, Spain}

\begin{abstract}

A complex signal carries a second-order statistical property that its ordinary power spectrum does not determine: its circularity. Circularity is characterized by complementary correlations, the cross-correlations between a signal and its complex conjugate, and distinguishes waveforms that may otherwise have identical power spectra. We study, using theory and
numerical simulations, how a nonlinear mechanical resonator responds to digitally modulated drives whose modulation signals differ in their circularity. Driven directly, the spectrum of complex vibrational amplitude fluctuations develops nonlinear features away from resonance that encode the higher-order modulus statistics of the modulation, but not its circularity. We then actuate the vibrations with a strong single-tone carrier that is weakly modulated by a coherent, broadband, circular waveform. The carrier sets a fixed-amplitude nonlinear working point, about which the response is widely linear and couples the modulation to its conjugate through two transfer functions $H_1$ and $H_2$. Because the modulation is circular, it is statistically orthogonal to its conjugate. As a result, $H_1$ and $H_2$ can be independently estimated from a single time-domain measurement of the complex vibrational amplitude fluctuations. In turn, we show that $H_2/H_1$ enables the rapid determination of both the Duffing and nonlinear damping coefficients of the resonator without an absolute phase calibration. This method, based on circularly modulated drives, may prove useful for characterizing slowly drifting devices, such as sliding graphene resonators, resonators fabricated on leaky dielectrics, and viscoelastic resonators based on moir\'e superlattices.
\end{abstract}

\maketitle
\newpage

\section{Introduction}
\label{sec:intro}

Two complex signals can have identical power spectra and yet
differ in their second-order statistics. One property not
captured by the ordinary power spectrum is circularity
\cite{Picinbono1994,Picinbono1995}.
A zero-mean complex signal $\pi(t)$ is said to be second-order
circular, or proper, if its complementary correlation
$\langle\pi(t+\tau)\pi(t)\rangle$ vanishes for all time lags
$\tau$. In particular, a nonzero $\langle\pi^2\rangle$,
corresponding to $\tau=0$, is a signature of noncircularity.
Equivalently, circularity at second order implies that the
complementary spectrum
$\langle\hat\pi(\Omega)\hat\pi(-\Omega)\rangle$ vanishes at all
frequencies $\Omega$, where $\hat\pi$ denotes the Fourier
transform of $\pi$. The distinction between the two spectra
lies in how frequency components are paired: the ordinary
power spectrum $\langle|\hat\pi(\Omega)|^2\rangle$ pairs
$\hat\pi(\Omega)$ with its conjugate $\hat\pi(\Omega)^*$,
whereas the complementary spectrum pairs $\hat\pi(\Omega)$
with $\hat\pi(-\Omega)$ without conjugation.

Circularity and complementary spectra are well-established
concepts in telecommunications, signal processing, and
radio-frequency electronics
\cite{SchreierScharf2010,Mandic2009}, where conjugate signal
components and related nonlinear effects arise in phenomena
such as image coupling in mixers, AM-to-PM conversion, and
spectral regrowth. Their role in nonlinear mechanics, however,
remains largely unexplored \cite{Schmid2023,BachtoldRMP}.
Here we investigate how a nonlinear mechanical resonator
responds to the circularity of its drive modulation and what
its vibrations reveal about both the modulation and the
nonlinear properties of the resonator.

The ordinary response spectrum of a linear resonator directly
driven by a modulated signal cannot distinguish modulations
with identical power spectra but different circularity.
We show that, in this configuration, weak mechanical
nonlinearities do not lift this ambiguity. They generate weak
spectral features outside the linear response band, which we
call nonlinear skirts, but these encode higher-order modulus
statistics of the response rather than the circularity of
the modulation.

We therefore consider a second configuration, in which a
strong carrier establishes a steady vibration amplitude about
which the response becomes widely linear. Small fluctuations
of the complex vibration amplitude are coupled to their complex
conjugates, giving rise to two transfer functions, or channels,
in the language of signal processing: a direct channel
$H_1(\Omega)$ and a conjugate channel $H_2(\Omega)$.
Unlike image coupling in an electronic mixer, the coupling
here originates from the resonator's own nonlinearities.
By choosing a circular modulation, we ensure that the modulation
and its complex conjugate are statistically orthogonal, allowing
the two channels to be probed separately. Each modulation
component at an offset $+\Omega$ from the carrier generates
a signal at $+\Omega$ through the direct channel and an idler
at $-\Omega$ through the conjugate channel.

This signal--idler response of a driven Duffing resonator has
been understood since the work of Dykman and Krivoglaz
\cite{DykmanKrivoglaz1979,Dykman1994}. It was later observed
experimentally as intermodulation gain in micromechanical
resonators~\cite{Almog2006} and exploited to characterize
fluctuations and squeezing about strongly driven nanomechanical
states \cite{Huber2020,Ochs2021a,Ochs2021b}.
Buks and Yurke extended this formalism to the Duffing--van der
Pol oscillator, showing that nonlinear damping, like the
Duffing nonlinearity, contributes to the conjugate channel
\cite{Buks2006}. The frequency dependence of the two channels
thus provides access to both nonlinear coefficients.

In this work, we address two complementary problems, corresponding to two forms of the oscillating force $F_d(t)$ driving the resonator. This force reads
\begin{equation}
F_d(t) = F_0 m(t) e^{\im\omega_d t} + {\rm c.c.}\,,
\label{eq:Fd_intro}
\end{equation}
where $\omega_d$ is the carrier frequency, $m(t)$ is a complex baseband modulation, and $F_0$ is the drive
amplitude. In Part~I, we apply a zero-mean modulation directly,
$m(t)=\pi(t)$, and investigate how its statistics are encoded
in the resonator's response. In Part~II, we weakly modulate
a strong carrier, $m(t)=1+\epsilon\pi(t)$ with $\epsilon\ll1$,
and show how a circular modulation allows the two response
channels to be reconstructed and both nonlinear coefficients
to be extracted. In both parts, we use digitally generated complex modulations
$\pi(t)$, which offer two key advantages. First, their circularity
and modulus moments can be varied independently while keeping
the ordinary power spectrum fixed, allowing us to isolate
their respective effects on the response (Part~I).
Second, the known modulation waveforms provide a phase-coherent
reference for cross-correlating the drive and the response (Part~II).

The study presented in Part~I relates to earlier work in which
higher-order moments of the complex vibrational amplitude characterize fluctuations that are not captured by the ordinary spectrum. Dykman and co-workers showed theoretically that such moments reveal the statistics of resonant frequency fluctuations
\cite{DykmanKhasin2010,Maizelis2011}, and Sun \emph{et al.} demonstrated this
experimentally for telegraph frequency noise in a resonantly driven
micromechanical resonator~\cite{Sun2015}. Here, by contrast, the statistical information to be recovered
is carried by the applied modulation itself.

In Part~II, we reconstruct the direct and conjugate channels from a single time-domain measurement about a carrier-driven working point, thereby extracting the conservative (Duffing) and dissipative nonlinear coefficients $\alpha$ and $\eta$. Our approach relies on three properties of the modulation:
its broad bandwidth, which allows the whole response band to be
probed in a single acquisition; its known time-domain waveform,
which provides a phase-coherent reference; and its circularity,
which allows the direct and conjugate channels to be separated
statistically rather than spectrally. The first two properties
distinguish our approach from swept-frequency and force-noise-based
measurements, respectively. The third allows the method to
remain applicable at low quality factors, even when the signal
and idler peaks are not spectrally resolved.

Established approaches to determining $\alpha$ and $\eta$
include fitting driven amplitude-frequency responses acquired
at several drive powers
\cite{Kozinsky2006,Kacem2009,Zaitsev2012,Eichler2011,Mahboob2015,
Samanta2018,Huang2019,Keskekler2021}, analyzing the
amplitude-dependent oscillation frequency and decay rate during
ringdown \cite{Polunin2016}, coupling mechanical vibrations to
a microwave cavity \cite{Singh2016}, and reconstructing the
(quasi-)energy landscape and the nature of stationary states
from the phase-space ringdown flow~\cite{Dumont2024}.

Our approach is particularly relevant in two regimes common
to two-dimensional resonators. First, the resonant frequency
may drift over the minutes required to acquire a family of
response curves, owing, for example, to gate-induced relaxation
in weakly clamped membranes \cite{Ying2022}, charge redistribution
in the gate dielectric \cite{Chen2026}, or viscoelasticity in
resonators based on moir\'e superlattices \cite{Zeng2025}.
A sufficiently short measurement can then probe the resonator
before its properties change appreciably. Second, at low quality
factors, the free-decay transient may last only a few tens of
mechanical oscillations, limiting the precision with which
amplitude-dependent frequency shifts and decay rates can be
measured. A continuously driven measurement is not limited by this constraint. Our method is thus not intended to supersede established
techniques in measurement precision, but to provide access
to both nonlinear coefficients when rapid characterization
at a fixed operating point is needed or when the quality
factor is low.

This work is based on numerical simulations. We use the parameters representative of the few-layer-graphene resonator reported in Ref. \cite{Zhang2025} as a realistic case. That experiment is relevant because the resonator was directly driven by a broadband, digitally modulated waveform, providing an experimental precedent for the class of modulations considered here.

The paper is organized as follows. Section~\ref{sec:model} introduces the mechanical model and the statistics of
the digital modulations. Part~I and Part~II then address the two problems
introduced above; Part~II also validates the extraction numerically and
analyzes its robustness and limitations. The final section discusses the results and outlines future directions.

\section{Model and definitions}
\label{sec:model}

\subsection{Equation of motion and the two nonlinear coefficients}

We model the resonator as a single mechanical mode whose displacement $z(t)$
obeys the driven Duffing--van der Pol equation:
\begin{equation}
\ddot z
+
\left[
\frac{\omega_m}{Q_m}
+
\frac{\eta}{m_{\rm eff}}z^2
\right]\dot z
+
\left[
\omega_m^2
+
\frac{\alpha}{m_{\rm eff}}z^2
\right]z
=
\frac{F_d(t)}{m_{\rm eff}}\,.
\label{eq:eom}
\end{equation}
Here $\omega_m=2\pi f_m$ is the angular resonant frequency, $Q_m$ is the
quality factor, and $m_{\rm eff}$ is the effective modal mass. The mechanical
bandwidth $W_m=f_m/Q_m$ is the full width at half maximum of the linear power resonance. The driving force $F_d(t)$ is centered
at $\omega_d$ close to $\omega_m$ and may be amplitude- or phase-modulated. The conservative nonlinearity is represented by the
Duffing coefficient $\alpha$. The nonlinear restoring force $\alpha z^3$ translates into an
amplitude-dependent resonant frequency. The response is softening for
$\alpha<0$ and hardening for $\alpha>0$. The dissipative nonlinearity is represented by the nonlinear damping coefficient
$\eta$. The nonlinear damping force $\eta z^2\dot z$ produces an amplitude-dependent decay rate, causing the
resonance to broaden as the oscillation amplitude increases \cite{Dykman1975,Dykman1984,LifshitzCross2010,Zaitsev2012,Eichler2011}.

We slowly modulate $F_d(t)$ on time scales $\ll2\pi/\omega_d$. We therefore express Eq.~(\ref{eq:eom}) within the rotating-wave approximation, writing $z(t)=u(t)\exp(\im\omega_d t)+{\rm c.c.}$ and $F_d(t)=\tilde{F}_d(t)\exp(\im\omega_dt)+{\rm c.c.}$, where $u(t)$ and $\tilde{F}_d(t)$ are slowly varying complex envelopes of the displacement and of the driving force, respectively \cite{Bogolyubov1961}. After discarding terms oscillating at $2\omega_d$ and faster, Eq.~(\ref{eq:eom}) becomes
\begin{equation}
\dot u
=
-\big(\Gamma_m+\Gamma_{\rm nl}|u|^2\big)u
-\im\big(\Delta\omega+\lambda|u|^2\big)u
-\im g(t)\,,
\label{eq:slowflow}
\end{equation}
with
\begin{equation}
\Gamma_m=\frac{\omega_m}{2Q_m}\,,
\quad
\Delta\omega=\omega_d-\omega_m\,,
\quad
\Gamma_{\rm nl}=\frac{\eta}{2m_{\rm eff}}\,,
\quad
\lambda=-\frac{3\alpha}{2\omega_m m_{\rm eff}}\,.
\label{eq:rates}
\end{equation}
We use the convention that $\lambda>0$ corresponds to a softening nonlinearity. The driving force modulation is $g(t)=\tilde{F}_d(t)/(2m_{\rm eff}\omega_d)\approx\tilde{F}_d(t)/(2m_{\rm eff}\omega_m)$. In Part~I, $g(t)=g_0\pi(t)$, with $\pi(t)$ a zero-mean complex signal defined in Sec.~\ref{subsecpi}. In Part~II, $g(t)=g_0[1+\epsilon\pi(t)]$, with $\epsilon\ll1$. Throughout, $g_0=F_0/(2m_{\rm eff}\omega_m)$.

For the numerical demonstrations in Parts~I and
II, we use parameters representative of the few-layer-graphene resonator of
Ref.~\cite{Zhang2025}: $f_m=56~{\rm MHz}$, $Q_m=100$, $m_{\rm eff}=2\times10^{-17}~{\rm kg}$, $\alpha=-10^{14}~{\rm kg\,m^{-2}\,s^{-2}}$, and $\eta=1.2\times10^{5}~{\rm kg\,m^{-2}\,s^{-1}}$. These values give $W_m=0.57~{\rm MHz}$, $\Gamma_m=2\pi\times284~{\rm kHz}$, $\Gamma_{\rm nl}=3.0\times10^{21}~{\rm m^{-2}\,s^{-1}}$, and $\lambda=2.1\times10^{22}~{\rm m^{-2}\,s^{-1}}$.

\subsection{The digital waveform $\pi(t)$}
\label{subsecpi}

In this work, $\pi(t)$ is a zero-mean, unit-power digital waveform,
\begin{equation}
\left\langle \pi\right\rangle=0\,,
\quad
\left\langle |\pi|^2\right\rangle=1\,,
\label{eq:pi_normalization}
\end{equation}
where $\langle\cdot\rangle$ denotes an ensemble average over realizations of
the waveform, specified in Sec.~\ref{sec:circularity_moments}. The waveform
$\pi(t)$ is constructed from a sequence of independent symbols $\{a_k\}$
transmitted at the symbol rate $R_{\rm sym}$, with symbol period
$T=1/R_{\rm sym}$, and shaped by a raised-cosine (RC) filter,
\begin{equation}
\pi(t)
=
C_\pi
\sum_k a_k p_{\rm RC}(t-kT)\,,
\label{eq:pi_rc}
\end{equation}
where $C_\pi$ is chosen to enforce Eq.~(\ref{eq:pi_normalization}) and
$k\in\mathbb{Z}$. The standard raised-cosine impulse response is
\begin{equation}
p_{\rm RC}(t)
=
\mathrm{sinc}\!\left(\frac{t}{T}\right)
\frac{
\cos\!\big(\pi\beta_r t/T\big)
}{
1-\big(2\beta_r t/T\big)^2
}\,,
\quad
\mathrm{sinc}(x)\equiv\frac{\sin\pi x}{\pi x}\,,
\label{eq:rc_time}
\end{equation}
where $\beta_r$ is a roll-off factor. The spectrum of $p_{\rm RC}$ is flat for
$|f|\leq(1-\beta_r)/2T$, rolls off as a raised cosine, and vanishes for
$|f|\geq W_{\rm RC}$, where the one-sided baseband bandwidth is
\begin{equation}
W_{\rm RC}
=
\frac{1+\beta_r}{2}R_{\rm sym}\,.
\label{eq:bwrc}
\end{equation}
In the numerical calculations, we set $R_{\rm sym}=0.8~W_m$ and
$\beta_r=0.35$, yielding $W_{\rm RC}=0.54~W_m$. Since the mechanical response
in the rotating frame extends over $|f|\lesssim W_m/2$, the waveform $\pi(t)$
covers the full response band.

\subsection{Circularity and moments}
\label{sec:circularity_moments}

Throughout, the symbols $a_k$ are independent, identically distributed and
zero-mean, and $\langle\cdot\rangle$ denotes an ensemble average over
realizations of the random symbol stream. For the symbols, $\langle\cdot\rangle$
is the mean over the set $\mathcal{C}$ of $M$ equiprobable constellation
points, given later in Eq.~(\ref{eq:constellations}); for example,
$\langle |a_k|^n\rangle = M^{-1}\sum_{a\in\mathcal{C}}|a|^n$, independent of
$k$. For the continuous waveform $\pi(t)$ and the steady-state response
$u^{(0)}(t)$, whose statistics vary periodically within each symbol interval,
$\langle\cdot\rangle$ denotes the average over realizations and over the
position within the symbol interval. The process
is therefore ergodic: a sufficiently long single realization samples all symbol
sequences and all positions within the symbol interval representatively, so
its time average equals this ensemble average. All moments in this work are
evaluated in this way, as time averages over a single record.

The circularity of $\pi(t)$ can be captured by the normalized zero-lag
complementary moment
\begin{equation}
\rho_\pi
=
\frac{
\left|\left\langle \pi^2\right\rangle\right|
}{
\left\langle|\pi|^2\right\rangle
}\,,
\label{eq:circularity_measure}
\end{equation}
with $\rho_\pi=0$ for circular complex waveforms and $\rho_\pi=1$ for
real-valued, maximally improper waveforms. For the symbol stream of
Eq.~(\ref{eq:pi_rc}), the ensemble average at fixed $t$ is
\begin{equation}
\left\langle\pi(t)^2\right\rangle
=
C_\pi^2\sum_{k,k'}\left\langle a_k a_{k'}\right\rangle
p_{\rm RC}(t-kT)\,p_{\rm RC}(t-k'T)
=
C_\pi^2\left\langle a_k^2\right\rangle\sum_k p_{\rm RC}(t-kT)^2\,,
\label{eq:filter_circularity}
\end{equation}
where $\langle a_k a_{k'}\rangle=\langle a_k^2\rangle\,\delta_{kk'}$.
Therefore, the pulse shape multiplies the symbol complementary moment by a real,
positive factor and cannot create or remove properness: a constellation with
$\langle a_k^2\rangle=0$ remains proper after raised-cosine pulse shaping,
whereas a real constellation remains improper.

We now introduce the moments of three different objects: the discrete symbols
$a_k$, the continuous pulse-shaped modulation waveform $\pi(t)$, and the
mechanically filtered linear response $u^{(0)}(t)$. We define the normalized
symbol moments by
\begin{equation}
s_n
=
\frac{\left\langle |a_k|^n\right\rangle}{\left\langle |a_k|^2\right\rangle^{n/2}}\,,
\label{eq:symbol_moments}
\end{equation}
the normalized modulation moments by
\begin{equation}
m_n
=
\frac{
\left\langle |\pi|^n\right\rangle
}{
\left\langle |\pi|^2\right\rangle^{n/2}
}\,,
\label{eq:drive_modulus_moments}
\end{equation}
and the normalized filtered-response moments by
\begin{equation}
\mu_n
=
\frac{
\left\langle |u^{(0)}|^n\right\rangle
}{
\left\langle |u^{(0)}|^2\right\rangle^{n/2}
}\,.
\label{eq:response_modulus_moments}
\end{equation}
Thus, $s_n$ characterizes the symbol constellation, $m_n$ the continuous
raised-cosine-shaped modulation waveform, and $\mu_n$ the response after linear
mechanical filtering.

\section{Part I: modulation statistics and the nonlinear response spectrum}
\label{sec:part1}

It has long been known that the response of a resonator can be used to infer the statistics of the fluctuations it experiences. Dykman and co-workers showed theoretically that
higher moments of the complex response can reveal frequency noise that remains
difficult to identify from the ordinary response spectrum
~\cite{DykmanKhasin2010,Maizelis2011}, and Sun \emph{et al.} demonstrated this
experimentally for random telegraph frequency noise~\cite{Sun2015}.

Here, we address a related but distinct problem: we determine which statistical properties of zero-mean digital modulations are encoded in the nonlinear response, when the modulations share the same ordinary power spectrum. We show that the response power spectrum is sensitive primarily to fluctuations of the filtered-response modulus. These fluctuations create weak nonlinear features outside the main response band, which we call skirts. In particular, we show that the integrated power of the
fluctuating cubic source underlying these skirts, that is, $-(\Gamma_{\rm nl}+\im\lambda)|u|^2u$ in Eq.~(\ref{eq:slowflow}), is governed by $\mu_6-2\mu_4+1$, with $\mu_n$ defined in Eq.~(\ref{eq:response_modulus_moments}). Circularity, by contrast, cannot be inferred from the response power spectrum.

\subsection{Digital waveform family}
\label{sec:family}

\begin{figure}[H]
\centering
\includegraphics{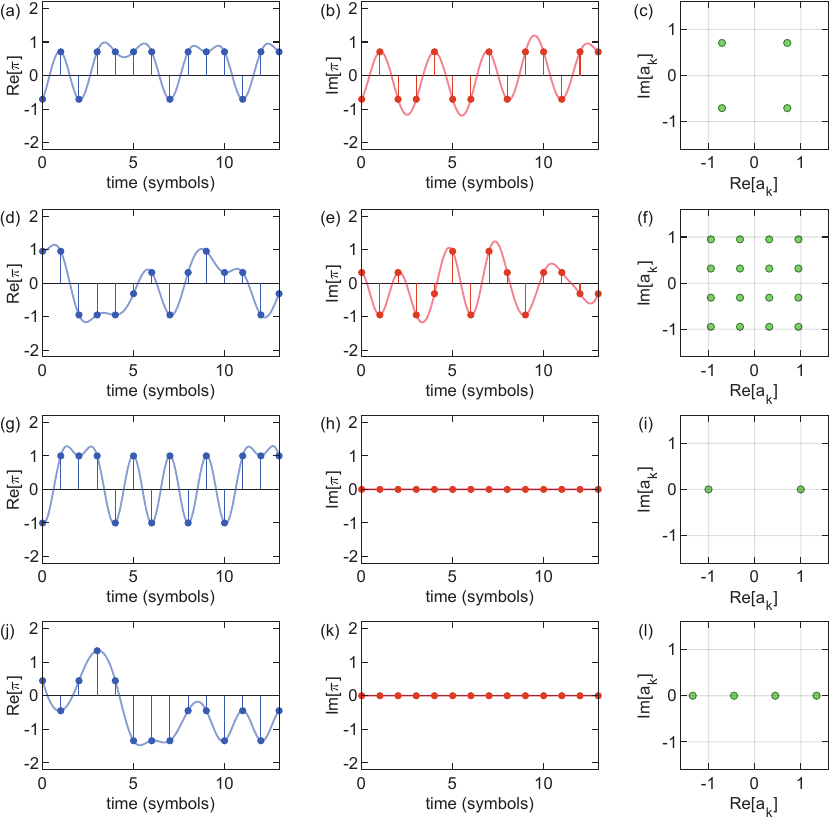}
\caption{The four digital baseband waveforms, one row per modulation scheme. Left and center: in-phase $\rm{Re}[\pi]$ and quadrature $\rm{Im}[\pi]$ components of
the raised-cosine-shaped, unit-power waveform $\pi(t)$, with symbols indicated at the
symbol instants. Right: corresponding normalized symbol
constellation. QPSK (a-c) and 16-QAM (d-f) use both quadratures and are proper at second
order; BPSK (g-i) and 4-PAM (j-l) are real-valued and maximally improper. All four
waveforms share the same pulse shape, baseband bandwidth, and average power.}
\label{fig:drives}
\end{figure}

Digitally modulated data streams allow circularity and modulus moments $m_n$ to be
varied independently while preserving the same ordinary power spectrum. This control makes it possible to separate the two statistics: by comparing driving modulations with comparable modulus moments but different circularity, or vice versa, we can determine which property a given response feature depends on.
We compare four waveform families with the same pulse shape, baseband bandwidth,
and average power: quadrature phase-shift keying (QPSK), 16-state quadrature
amplitude modulation (16-QAM), binary phase-shift keying (BPSK), and
four-level pulse-amplitude modulation (4-PAM). The corresponding in-phase and
quadrature waveforms and symbol constellations are shown in
Fig.~\ref{fig:drives}. Their unit-power symbol constellations are
\begin{align}
\text{QPSK:}
&\quad
a_k\in\{\pm1\pm\im\}/\sqrt{2}\,,
&
\text{16-QAM:}
&\quad
a_k\in
\big(
\{\pm1,\pm3\}
+
\im\{\pm1,\pm3\}
\big)/\sqrt{10}\,,
\nonumber\\
\text{BPSK:}
&\quad
a_k\in\{\pm1\}\,,
&
\text{4-PAM:}
&\quad
a_k\in\{\pm1,\pm3\}/\sqrt{5}\,.
\label{eq:constellations}
\end{align}

The complex constellations, QPSK and 16-QAM, satisfy $\left\langle a_k^2\right\rangle=0$ and are therefore proper at second order. The real constellations, BPSK and 4-PAM,
satisfy $\left\langle a_k^2\right\rangle=\left\langle |a_k|^2\right\rangle=1$ and are maximally improper. The four constellations are symmetric under $a_k\rightarrow-a_k$, so all odd moments of $a_k$, such as $\langle a_k\rangle$ and $\langle a_k^3\rangle$, vanish. At the symbol level, the modulus hierarchy is described by $s_n$ defined by Eq.~(\ref{eq:symbol_moments}).
Constant-modulus constellations, for which every symbol has the same magnitude $|a_k|$, such as QPSK and BPSK, satisfy
$s_4=s_6=1$. By contrast, multilevel constellations such as 16-QAM and 4-PAM
have larger fourth- and sixth-order symbol moments. These quantities
characterize the constellation alone and are independent of pulse shaping.

Applying the same raised-cosine pulse shape, symbol rate, roll-off factor, and
power normalization to all four constellations produces continuous waveforms $\pi(t)$ with
matched ordinary spectra. Their complementary statistics and modulus-moment
hierarchies nevertheless remain different (see Table~\ref{tab:drives}). The circularity of the pulse-shaped waveform is quantified by $\rho_\pi$
defined in Eq.~(\ref{eq:circularity_measure}). It should not be confused with
the second modulus moment $m_2$, which equals unity identically by
normalization. The higher-order modulus statistics of the pulse-shaped waveform are
described by the modulation moments $m_n$ defined in
Eq.~(\ref{eq:drive_modulus_moments}).

\begin{table}[h]
\centering
\caption{Statistical properties of the four digital waveform families. The
symbol moments $\langle a_k^2\rangle$, $s_4$ and $s_6$ characterize the
constellation; $\rho_\pi$, $m_4$ and $m_6$ characterize the unit-power
raised-cosine-shaped waveform $\pi(t)$. Pulse shaping preserves circularity
($\rho_\pi$ follows $\langle a_k^2\rangle$) but raises the modulus moments,
including for the constant-modulus QPSK and BPSK constellations. All tabulated
quantities are independent of the resonator.}
\label{tab:drives}
\begin{tabular}{lcccccc}
\hline\hline
waveform & $\langle a_k^2\rangle$ & $s_4$ & $s_6$ & $\rho_\pi$ & $m_4$ & $m_6$ \\
\hline
QPSK   & 0 & 1    & 1    & 0 & 1.233 & 1.722 \\
16-QAM & 0 & 1.32 & 1.96 & 0 & 1.482 & 2.675 \\
BPSK   & 1 & 1    & 1    & 1 & 1.462 & 2.551 \\
4-PAM  & 1 & 1.64 & 2.92 & 1 & 1.966 & 4.847 \\
\hline\hline
\end{tabular}
\end{table}

Comparing $s_n$ with $m_n$ shows that pulse shaping raises the modulus moments
of all four waveforms and separates BPSK from QPSK: the two have identical
symbol moments, but the real BPSK waveform passes through zero whenever
consecutive symbols differ, about twice as often as QPSK, and therefore
acquires substantially larger modulus fluctuations.

\subsection{Response to direct digital driving}

\begin{figure}[b]
\centering
\includegraphics{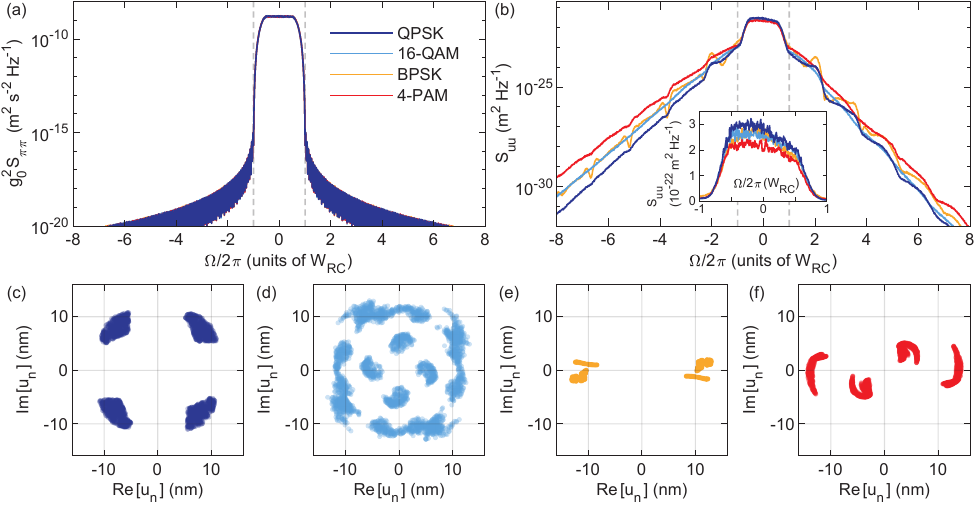}
\caption{Response of the nonlinear resonator to the zero-mean
digital envelope $g(t)=g_0\pi(t)$ with $g_0=2.6\times10^{-2}~{\rm m\,s^{-1}}$ and $\Delta\omega=-\Gamma_m$. (a) Ordinary modulation spectra $S_{\pi\pi}(\Omega)$ for
the four waveforms. The spectra coincide because the four modulations share the same pulse shape and symbol power. (b) Corresponding ordinary response spectra $S_{uu}(\Omega)$. The nonlinear skirts separate according to the higher-order modulus statistic $\mathcal{M}_\mathrm{skirt}$ of the filtered linear response. The vertical dashed lines indicate
the modulation band set by the RC filter. Inset: $S_{uu}(\Omega)$ on a linear scale within the RC filter bandwidth. (c)-(f) Complex response samples
$u_n=u(nT)$, with $T=1/R_{\rm sym}$, after compensation for the response delay
and removal of a constant detection phase.}
\label{fig:partI}
\end{figure}

We drive the resonator directly with the zero-mean digital envelope
\begin{equation}
g(t)=g_0\pi(t)
\end{equation}
for each of the four waveform families and compute the corresponding response
spectrum $S_{uu}(\Omega)$. We choose
$g_0=2.6\times10^{-2}~{\rm m\,s^{-1}}$, for which a continuous-tone drive $g(t)=g_0$ at
the same detuning would reach the working point $\lambda |u|^2=1.5\Gamma_m$, corresponding to $|u|=11.1~{\rm nm}$. We set the detuning to
$\Delta\omega=-\Gamma_m$, placing the drive half a mechanical linewidth below
resonance. The same drive amplitude and detuning are used for all four waveforms, so that
only their statistics differ. Figure~\ref{fig:partI}(a) shows the power spectral densities of the four
modulations,
\begin{equation}
S_{\pi\pi}(\Omega)=\frac{dt}{N_{\rm seg}L}\sum_{k=1}^{N_{\rm seg}}
\left|\hat\pi_k(\Omega)\right|^2
\simeq\frac{dt}{L}\left\langle\left|\hat\pi(\Omega)\right|^2\right\rangle\,,
\label{eq:Spipi}
\end{equation}
defined over positive and negative $\Omega$ and normalized so that
$\int S_{\pi\pi}\,d\Omega/2\pi=\langle|\pi|^2\rangle$. Here, $\hat\pi_k$ is the windowed discrete Fourier transform of the $k$-th of
$N_{\rm seg}$ overlapping segments of length $L$, $dt$ is the sampling
interval, and the average over segments estimates the ensemble average
$\langle\cdot\rangle$. The spectra coincide because the four modulations share the same pulse shape and symbol power. Figure~\ref{fig:partI}(b) shows the corresponding
ordinary response spectra $S_{uu}(\Omega)$, defined in the same way as $S_{\pi\pi}$ in Eq.~(\ref{eq:Spipi}). Their main lobes nearly coincide,
whereas the spectra separate in the weak broadband skirts outside the main
response band.

The origin of these skirts can be understood as the response to the nonlinear source in Eq.~(\ref{eq:slowflow}), $-\kappa |u|^2u$, with $\kappa=\Gamma_{\rm nl}+\im\lambda$.
Denoting $u^{(0)}(t)$ the linear response, we express the fluctuation $\ell(t)$ of $|u^{(0)}(t)|^2$ about its mean as
\begin{equation}
\ell(t)=|u^{(0)}(t)|^2-\sigma^2\,, \label{doft}
\end{equation}
with the constant $\sigma^2=\left\langle |u^{(0)}(t)|^2\right\rangle$. Expanding $u(t)\simeq u^{(0)}(t)+u^{(1)}(t)$ with $u^{(1)}=O(\kappa)$, we obtain from Eq.~(\ref{eq:slowflow})
\begin{equation}
\dot{u}^{(1)}=-(\Gamma_m+\im\Delta\omega)u^{(1)}-\kappa|u^{(0)}|^2u^{(0)}\,.\label{equation:u1}
\end{equation}
The Fourier transform of Eq.~(\ref{equation:u1}) yields
\begin{equation}
\hat{u}^{(1)}(\Omega)\simeq\frac{-\kappa}{\Gamma_m+\im(\Omega+\Delta\omega)}\left(\langle|u^{(0)}|^2\rangle \hat{u}^{(0)}(\Omega)+\frac{1}{2\pi}\hat{\ell}(\Omega)\ast\hat{u}^{(0)}(\Omega)\right)\,.\label{u1}
\end{equation}
If $\hat u^{(0)}(\Omega)$ is confined primarily
to $|\Omega|\lesssim W_{\rm RC}$, then $\hat{\ell}(\Omega)$ in Eq.~(\ref{u1}) contains frequency
components up to order $2W_{\rm RC}$ [see Eq.~(\ref{doft})], and the convolution $\hat{\ell}(\Omega)\ast\hat{u}^{(0)}(\Omega)$ contains
components up to order $3W_{\rm RC}$. This progression is directly visible in the response spectrum [Fig.~\ref{fig:partI}(b)]: the skirts, $\propto|\hat u^{(1)}|^2$, drop at $|\Omega| = W_{\rm RC}$, $2W_{\rm RC}$, and $3W_{\rm RC}$ as each successive contribution reaches its band edge. The leading nonlinear correction therefore
contains spectral weight outside the main response band, where it appears as
the observed skirts. Away from resonance, $\hat{u}^{(0)}\simeq0$, so the first term in the
parentheses of Eq.~(\ref{u1}), proportional to $\hat u^{(0)}(\Omega)$,
vanishes, and the response is generated by the fluctuating term
$\ell(t)u^{(0)}(t)$ alone. The total power of this fluctuating source, i.e.,
the area under its power spectrum, is
\begin{align}
\left\langle
\left|\ell(t)u^{(0)}(t)\right|^2
\right\rangle
&=
\left\langle
\left(
|u^{(0)}(t)|^2-\sigma^2
\right)^2
|u^{(0)}(t)|^2
\right\rangle
\nonumber\\
&=
\left\langle |u^{(0)}(t)|^6\right\rangle
-
2\sigma^2
\left\langle |u^{(0)}(t)|^4\right\rangle
+
\sigma^6
\nonumber\\
&=
\left(
\mu_6-2\mu_4+1
\right)\sigma^6\,,
\label{eq:fluctuating_source_power}
\end{align}
with $\mu_n$ defined by Eq.~(\ref{eq:response_modulus_moments}).
We therefore find that the dimensionless response statistic
\begin{equation}
\mathcal M_{\rm skirt}
\equiv
\mu_6-2\mu_4+1
\label{eq:partI_Mskirt}
\end{equation}
governs the total power of the mechanically unfiltered, fluctuating nonlinear source. The measured skirt power $P_\mathrm{skirt}$ further includes the
additional frequency-dependent filtering by the mechanical susceptibility. From Eq.~(\ref{u1}), to leading order the measured skirt power reads
\begin{equation}
P_\mathrm{skirt}\simeq\int_{\rm skirt}
\frac{d\Omega}{2\pi}S_{u^{(1)}u^{(1)}}(\Omega)\simeq|\kappa|^2
\int_{\rm skirt}
\frac{d\Omega}{2\pi}
\frac{1}{\Gamma_m^2+(\Omega+\Delta\omega)^2}
S_{\Xi\Xi}(\Omega)\,,
\label{eq:measured_skirt_integral}
\end{equation}
where $\Xi=\ell u^{(0)}$ and $S_{\Xi\Xi}(\Omega)$ is such that $\int S_{\Xi\Xi} d\Omega/2\pi=\langle|\ell u^{(0)}|^2\rangle=\mathcal{M}_\mathrm{skirt}\sigma^6$.

\begin{table}[b]
\centering
\caption{Statistics of the mechanically filtered linear response
$u^{(0)}(t)$. Here $\rho_u$ is
the normalized complementary moment, $\mu_4$ and $\mu_6$ are normalized
modulus moments, and
$\mathcal M_{\rm skirt}=\mu_6-2\mu_4+1$ determines the integrated power of
the fluctuating cubic source in Eq.~(\ref{eq:slowflow}).}
\label{tab:partI_response_moments}
\begin{tabular}{lcccc}
\hline\hline
Waveform
&
$\rho_u$
&
$\mu_4$
&
$\mu_6$
&
$\mathcal M_{\rm skirt}$
\\
\hline
QPSK   & 0.00 & 1.273 & 1.863 & 0.317\\
16-QAM & 0.01 & 1.505 & 2.786 & 0.777\\
BPSK   & 0.92 & 1.392 & 2.342 & 0.558\\
4-PAM  & 0.92 & 1.868 & 4.420 & 1.684\\
\hline\hline
\end{tabular}
\end{table}

Table~\ref{tab:partI_response_moments} displays the normalized complementary
moment and higher-order modulus moments of the filtered linear response in the
presence of the four different modulations. The fourth-order response moment
$\mu_4$ increases in the order QPSK, BPSK, 16-QAM, and 4-PAM. The same ordering
is obtained from $\mu_6$ and from the full statistic $\mathcal M_{\rm skirt}$.
By contrast, the normalized complementary moment
\begin{equation}
\rho_u
=
\frac{
\left|\left\langle \left(u^{(0)}\right)^2\right\rangle\right|
}{
\left\langle |u^{(0)}|^2\right\rangle
}\,,
\label{eq:rho_u}
\end{equation}
which quantifies the impropriety of the linear response, does not follow the
ordering of $\mathcal M_{\rm skirt}$. QPSK and 16-QAM both yield nearly proper
linear responses, with $\rho_u\simeq0$, yet their values of
$\mathcal M_{\rm skirt}$ differ substantially. Conversely, BPSK and 4-PAM
produce responses with the same value $\rho_u=0.92$, while their
$\mathcal M_{\rm skirt}$ values differ by a factor of three. This value is
smaller than unity because the detuned resonator responds differently at
$\pm\Omega$ and thereby partly mixes the two quadratures \cite{Zhang2025}. The response spectrum
therefore reflects higher-order fluctuations of the filtered-response modulus
rather than circularity alone.

The same statistics are also reflected in how the nonlinearity reshapes the total response power. Because the four drives share the same ordinary power spectrum, their linear response power is identical, so any difference in total response power is nonlinear. The nonlinearity redistributes power from the in-band response into the skirts [higher skirt power is associated with lower in-band power, see inset to Fig.~\ref{fig:partI}(b)] and dissipates part of it, so the total response power [the area under $S_{uu}$ in Fig.~\ref{fig:partI}(b)] is smaller than the total linear response power. The reduction ranges from 2.9\% for QPSK, which has the smallest $\mathcal M_{\rm skirt}$, to 22.7\% for 4-PAM, which has the largest $\mathcal{M}_\mathrm{skirt}$.

The complex response samples in Figs.~\ref{fig:partI}(c)--\ref{fig:partI}(f) make circularity
directly visible: the proper QPSK and 16-QAM responses are spread across both
quadratures of the complex plane, whereas the improper BPSK and 4-PAM responses
remain close to the real axis. These samples complement the spectral analysis:
circularity is clearly present in the time-domain response, yet it cannot be
resolved from the response spectrum. We now turn to a different configuration, in which a circular modulation is superimposed on a
strong carrier that sets a working point, and circularity becomes the key to
separating the two response channels.

\section{Part II: estimating $\alpha$ and $\eta$ with a circular probe}
\label{sec:part2}

Here we apply the digital waveform as a weak modulation of a strong carrier,
\begin{equation}
g(t)=g_0\big[1+\epsilon\pi(t)\big]\,,
\label{eq:drive}
\end{equation}
where $\epsilon\ll1$ is the modulation depth. The carrier sets a steady
nonlinear working point $\bar u$, defined as the stationary solution of
Eq.~(\ref{eq:slowflow}) for $g(t)=g_0$. Writing $r=|\bar u|^2$, its amplitude
reads
\begin{equation}
r\left[
\big(\Gamma_m+\Gamma_{\rm nl}r\big)^2
+
\big(\Delta\omega+\lambda r\big)^2
\right]
=
|g_0|^2\,.
\label{eq:workingpoint}
\end{equation}
The weak modulation produces a small vibrational fluctuation about this working point. As we show below, its direct and conjugate response channels contain the information
needed to determine the two nonlinear coefficients.

\subsection{Widely linear response and the conjugate channel}
\label{sec:widelylinear}

Below, we derive the widely linear response about a strongly driven nonlinear
working point. Its conjugate channel couples mirror-frequency components into
a signal-idler structure and provides information about both the conservative
and dissipative nonlinearities. The derivation follows the Duffing--van der Pol
fluctuation theory of Buks and Yurke~\cite{Buks2006}. Our contribution is to
pose the determination of the nonlinear coefficients as an inverse problem:
the two channels are reconstructed from the measured response and used to
infer the coefficients.

Writing $u(t) = \bar u + v(t)$, where $v(t)$ is a small fluctuation about the steady working point $\bar u$ and $\delta g(t) = g(t) - g_0 = g_0\epsilon\pi(t)$ is the corresponding fluctuation of the drive, we linearize Eq.~(\ref{eq:slowflow}) in $v$ and obtain
\begin{equation}
\dot v
=
-A v
-c v^*
-\im\delta g\,,
\label{eq:linearized}
\end{equation}
with
\begin{equation}
A=\Gamma_2+\im\Delta_2\,,
\quad
c=(\Gamma_{\rm nl}+\im\lambda)\bar u^2\,,
\label{eq:Ac}
\end{equation}
and
\begin{equation}
\Gamma_2=\Gamma_m+2\Gamma_{\rm nl}r\,,
\quad
\Delta_2=\Delta\omega+2\lambda r\,,
\quad
r=|\bar u|^2\,.
\label{eq:G2D2}
\end{equation}
The term $cv^*$ in Eq.~(\ref{eq:linearized}) originates from the variation
\begin{equation}
\delta\!\left(|u|^2u\right)
=
2|\bar u|^2v+\bar u^2v^*\,.
\end{equation}
The coefficient $c$ couples the fluctuation to its complex conjugate. The real and imaginary parts of its
prefactor, $\Gamma_{\rm nl}+\im\lambda$, are set by the nonlinear damping and
Duffing coefficients, respectively, while its phase also contains that of
$\bar u^2$, and hence depends on the drive phase reference. The resulting frequency-domain response is widely linear (see Appendix~A):
\begin{equation}
\hat v(\Omega)
=
H_1(\Omega)\widehat{\delta g}(\Omega)
+
H_2(\Omega)\widehat{\delta g}(-\Omega)^*\,,
\label{eq:WLresponse}
\end{equation}
where
\begin{equation}
H_1(\Omega)
=
\frac{-\im(\im\Omega+A^*)}{D(\Omega)}\,,
\quad
H_2(\Omega)
=
\frac{-\im c}{D(\Omega)}\,,
\label{eq:H1H2}
\end{equation}
and
\begin{equation}
D(\Omega)
=
(\im\Omega+A)(\im\Omega+A^*)-|c|^2\,.
\label{eq:denominator}
\end{equation}
The direct channel $H_1$ relates the response at $\Omega$ to the modulation component $\hat\pi(\Omega)$ at the
same offset, whereas the conjugate channel $H_2$ relates it to the
complex-conjugated modulation $\hat\pi(-\Omega)^*$ at the mirror offset $-\Omega$. In the linear limit
$c\rightarrow0$, $H_1\rightarrow-\im/(\im\Omega+A)$ and $H_2\rightarrow0$. Thus $H_2$ exists only because the driven
nonlinear state couples the two mirror-frequency components.

The two channels have a simple signal-idler interpretation. To see this, we
consider a single modulation tone at offset $+\Omega_0$,
\begin{equation}
\delta g(t)=g_{\Omega_0}e^{\im\Omega_0 t}\,.
\end{equation}
From Eq.~(\ref{eq:WLresponse}), the steady-state response is
\begin{equation}
v(t)
=
H_1(\Omega_0)\,g_{\Omega_0}\,e^{\im\Omega_0 t}
+
H_2(-\Omega_0)\,g_{\Omega_0}^*\,e^{-\im\Omega_0 t}\,.
\label{eq:signal_idler}
\end{equation}
The first term, at the same offset as the modulation, is the signal, carried by
the direct channel. The second term appears at the mirror offset $-\Omega_0$,
where the modulation itself has no spectral component: this idler is generated
purely through the conjugate channel. The idler is phase-conjugate to the
signal: a phase shift $g_{\Omega_0}\rightarrow g_{\Omega_0}e^{\im\phi}$ rotates
the signal by $+\phi$ and the idler by $-\phi$. In the laboratory frame, the two
components appear at $\omega_d+\Omega_0$ and $\omega_d-\Omega_0$, respectively
\cite{Almog2006,Buks2006,Ochs2021a,Ochs2021b}.

As defined in Eq.~(\ref{eq:Ac}), the strength of $c$ and its phase relative to
$\bar u^2$ are set by the two nonlinearities. Thus the conjugate response
contains information about both $\Gamma_{\rm nl}$ and $\lambda$, and hence
about $\eta$ and $\alpha$. However, these coefficients cannot be read directly
from $\arg H_2$, because this phase also depends on the arbitrary phase
references of the detection and of the drive (Sec.~\ref{sec:gauge}).

The dynamics of small perturbations about the working point is easily
understood by treating $v$ and $v^*$ as a pair. Writing Eq.~(\ref{eq:linearized}) together with its complex conjugate gives
\begin{equation}
\frac{d}{dt}
\begin{bmatrix} v \\ v^* \end{bmatrix}
=
-\begin{bmatrix} A & c \\ c^* & A^* \end{bmatrix}
\begin{bmatrix} v \\ v^* \end{bmatrix}
-\im
\begin{bmatrix} \delta g \\ -\delta g^* \end{bmatrix}.
\label{eq:matrix_form}
\end{equation}
In the absence of modulation ($\delta g=0$), small perturbations about the
working point evolve as $e^{st}$, where $s$ is an eigenvalue of the $2\times2$ matrix in Eq.~(\ref{eq:matrix_form}),
\begin{equation}
s_\pm
=
-\Gamma_2
\pm
\sqrt{|c|^2-\Delta_2^2}\,.
\label{eq:eigenrates}
\end{equation}
These eigenvalues also set the poles of the two response channels: $D(\Omega)=0$
in Eq.~(\ref{eq:denominator}) at $\Omega_\pm=-\im s_\pm$. When $|c|>|\Delta_2|$, both eigenvalues are real and the fluctuations decay at
two distinct rates, $-s_\pm$. When $|\Delta_2|>|c|$, the eigenvalues form a complex-conjugate pair,
\begin{equation}
s_\pm
=
-\Gamma_2
\pm
\im\omega_{\rm fl}\,,
\quad
\omega_{\rm fl}
=
\sqrt{\Delta_2^2-|c|^2}\,.
\label{eq:wfl}
\end{equation}
In this regime, the two fluctuation quadratures decay at the common rate
$\Gamma_2$ while rotating into one another at the frequency
$\omega_{\rm fl}$. At the operating point of Sec.~\ref{sec:validation}, $\Delta_2=2\Gamma_m$ and
$|c|\simeq1.5\Gamma_m$, so the fluctuations are in this second regime, with
$\omega_{\rm fl}\simeq1.3\Gamma_m$ and $\Gamma_2\simeq1.4\Gamma_m$.

The eigenvalues $s_\pm$ also determine whether the signal and idler responses
can be resolved spectrally. When $\omega_{\rm fl}\gg\Gamma_2$, they form
resolved spectral features at offsets $\pm\omega_{\rm fl}$ and can be analyzed
separately, as in high-quality-factor pump-probe measurements
\cite{Ochs2021a,Ochs2021b}. Indeed, the denominator of the transfer functions factorizes as
$D(\Omega)=[\Gamma_2+\im(\Omega-\omega_{\rm fl})][\Gamma_2+\im(\Omega+\omega_{\rm fl})]$,
so that the response consists of two Lorentzian features centered at
$\pm\omega_{\rm fl}$, each of half-width $\Gamma_2$. At the working point used in our numerical simulations,
defined by $\Delta\omega=-\Gamma_m$ and $\lambda r=1.5\Gamma_m$, however,
\begin{equation}
\Gamma_2/2\pi\simeq400~{\rm kHz}\,,
\quad
\omega_{\rm fl}/2\pi\simeq370~{\rm kHz}\,,
\end{equation}
so the two features overlap strongly and cannot be isolated by fitting separate peaks. The cross-spectral reconstruction developed below does not require spectral
resolution and therefore applies whether or not the two features are resolved.

\subsection{Separating $H_1$ and $H_2$ with a circular probe}
\label{sec:selforth}

We now show that a circular, coherent, broadband probe allows us to separate $H_1$ and $H_2$ using a single measurement of the complex fluctuation $v(t)$. After computing the Fourier transform $\hat{v}(\Omega)$, we correlate it with $\widehat{\delta g}(\Omega)^*$ and $\widehat{\delta g}(-\Omega)$. From Eq.~(\ref{eq:WLresponse}), we then obtain the normal equations
\begin{equation}
\begin{bmatrix}
\langle|\widehat{\delta g}(\Omega)|^2\rangle
&
\langle\widehat{\delta g}(\Omega)
\widehat{\delta g}(-\Omega)
\rangle^*
\\
\langle\widehat{\delta g}(\Omega)
\widehat{\delta g}(-\Omega)\rangle
&
\langle|\widehat{\delta g}(-\Omega)|^2\rangle
\end{bmatrix}
\begin{bmatrix}
H_1(\Omega)\\
H_2(\Omega)
\end{bmatrix}
=
\begin{bmatrix}
\langle\hat v(\Omega)\widehat{\delta g}(\Omega)^*\rangle\\
\langle\hat v(\Omega)\widehat{\delta g}(-\Omega)\rangle
\end{bmatrix}\,.
\label{eq:normaleqs}
\end{equation}
We recall that $\langle\cdot\rangle$ is the ensemble average over realizations
of the symbol stream (and, when present, of the detector noise); from a single
record it is estimated by averaging over segments, as described later in
Sec.~\ref{sec:validation}. The common normalization of the estimated spectra
cancels in Eq.~(\ref{eq:normaleqs}). The off-diagonal elements are the
complementary spectrum of the modulation and its complex conjugate. They vanish for a
circular waveform, so that $\widehat{\delta g}(\Omega)$ and
$\widehat{\delta g}(-\Omega)^*$ are statistically orthogonal. Therefore, $H_1$
and $H_2$ can be estimated independently from the same measurement of $v(t)$.

For a finite time-domain measurement, the estimated complementary spectrum does not vanish
exactly, even for an ideally circular modulation. We find that spectral leakage and the
finite number of averages produce a small residual correlation between the
modulation and its complex conjugate. Instead of setting this term to zero, we
retain its measured value in Eq.~(\ref{eq:normaleqs}) and solve the full
$2\times2$ system. This removes the resulting finite-record bias and preserves
the separation of $H_1$ and $H_2$ without requiring exact orthogonality in
every frequency bin.

\subsection{Phase-calibration-free extraction}
\label{sec:gauge}

The key to extracting the nonlinear coefficients is that, although the
absolute phase of the conjugate response $H_2$ depends on the arbitrary phase references of the detection and of the drive, the frequency
dependence of the ratio $H_2/H_1$ does not. The reconstruction above yields the
complex functions $H_1(\Omega)$ and $H_2(\Omega)$ across the modulation band,
but the phase conventions of the modulation and detection must first be
separated from the physical response. 

Experimentally, the fluctuation is measured through two real quadratures, $v(t)=i(t)+\im q(t)$, themselves measured relative to the carrier phase with a dual-quadrature lock-in amplifier. The
complex trace $v(t)$, and hence $\hat v(\Omega)$, is
reconstructed from these two simultaneous measurements. The quadratures $i$ and $q$ are
fixed by a readout reference phase $e^{\im\theta}$ at the detector's phase plane, which multiplies both $H_1$ and $H_2$ and therefore cancels in
their ratio.

By contrast, a shift $\phi_d$ of the drive-phase reference leaves
$H_1$ unchanged but transforms the conjugate channel as
\begin{equation}
H_2(\Omega)\rightarrow H_2(\Omega)e^{2\im\phi_d}\,.
\label{eq:drivegauge}
\end{equation}
This follows directly from the circularity of the probe: the complementary spectrum $\langle\hat\pi(\Omega)\hat\pi(-\Omega)\rangle$ vanishes, the normal equations (\ref{eq:normaleqs}) decouple, and the two channels reduce to $H_1(\Omega)\propto\langle\hat v(\Omega)\hat\pi(\Omega)^*\rangle$ and $H_2(\Omega)\propto\langle\hat v(\Omega)\hat\pi(-\Omega)\rangle$. A drive-phase shift rotates both the response and the modulation, $\hat v\to\hat v e^{\im\phi_d}$ and $\hat\pi\to\hat\pi e^{\im\phi_d}$. In $H_1$, which pairs $\hat v$ with $\hat\pi^*$, the two factors cancel, leaving $H_1$ unchanged; in $H_2$, which pairs $\hat v$ with $\hat\pi$, they add, giving the factor $e^{2\im\phi_d}$. The same transformation holds for the full reconstruction. Because $H_1$ and $H_2$ share the denominator $D(\Omega)$, their ratio simplifies to
\begin{equation}
\big(\im\Omega+A^*\big)
\frac{H_2(\Omega)}{H_1(\Omega)}
=
c e^{2\im\phi_d}=C\,,
\label{eq:ratio}
\end{equation}
with $C$ a complex constant. Therefore, the unknown drive phase reference only affects $C$, while the frequency dependence is set by
$A^*=\Gamma_2-\im\Delta_2$. We determine $A^*$ by fitting the (overdetermined) Eq.~(\ref{eq:ratio}) across all frequency bins. Once $A^*=\Gamma_2-\im\Delta_2$ has been determined, $\eta$ and $\alpha$ are obtained from Eqs.~(\ref{eq:rates}) and (\ref{eq:G2D2}):
\begin{equation}
\eta
=
\frac{m_{\rm eff}(\Gamma_2-\Gamma_m)}{r}\,,
\quad
\alpha
=
-\frac{\omega_m m_{\rm eff}(\Delta_2-\Delta\omega)}{3r}\,.
\label{eq:extraction}
\end{equation}
The linear parameters $\Gamma_m$ and $\Delta\omega$ are obtained independently
from the small-amplitude response, while
$r=|\bar u|^2$ is obtained from the calibrated steady displacement. The absolute
values of $\alpha$ and $\eta$ therefore depend on the displacement calibration (but their ratio $\alpha/\eta$ does not).

As a result, it is possible to determine the two nonlinear coefficients from a single broadband measurement of $v(t)$. The circular modulation
separates $H_1$ and $H_2$, the frequency dependence
of $H_2/H_1$ determines the phase-reference-independent parameters $\Gamma_2$ and
$\Delta_2$, and the calibrated working-point amplitude converts these
quantities into $\eta$ and $\alpha$ through Eq.~(\ref{eq:extraction}). In the following section, we test our method numerically and quantifies its accuracy.

\subsection{Numerical validation}
\label{sec:validation}

We validate the complete extraction procedure using the parameter values of
Sec.~\ref{sec:model}. The resonator is operated at the working point $\lambda r=1.5\Gamma_m$, $|\bar u|=11.1~{\rm nm}$, with detuning $\Delta\omega=-\Gamma_m$. We apply a weak broadband QPSK
modulation of depth $\epsilon=4\%$. Because the modulation is known and
circular, it provides statistically orthogonal reference inputs for
reconstructing $H_1$ and $H_2$; because it is broadband, a single time-domain
measurement of $v(t)$ probes the full response band. Each simulation
contains $N_{\rm sym}=2^{16}$ symbols.

\begin{figure}[b]
\centering
\includegraphics{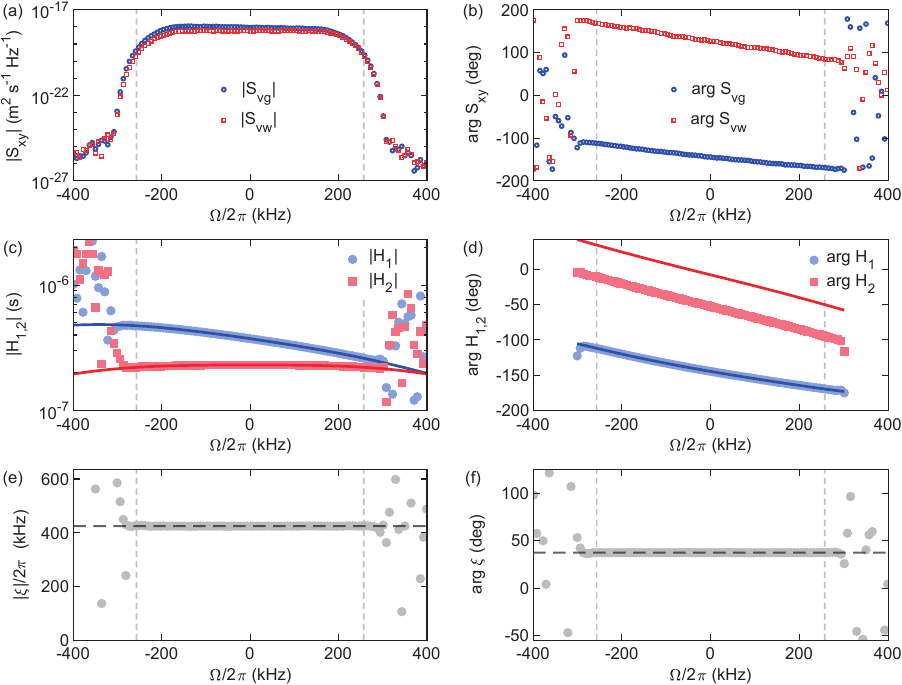}
\caption{Numerical validation of the widely linear reconstruction of $H_1$ and $H_2$ and the
extraction of $\alpha$ and $\eta$ at the working point $\Delta\omega=-\Gamma_m$,
$\lambda r=1.5\Gamma_m$, using a noiseless QPSK modulation of depth
$\epsilon=4\%$. (a,b) Cross-spectra $S_{vg}(\Omega)$ and $S_{vw}(\Omega)$
defined by Eqs.~(\ref{jmSvg}) and (\ref{jmSvw}). (c,d) Reconstructed channels
$H_1$ and $H_2$ (markers), compared with the analytic expressions in
Eq.~(\ref{eq:H1H2}) (curves). The constant phase offset of $H_2$ is the
drive phase reference of Eq.~(\ref{eq:drivegauge}). (e,f) Ratio $\xi(\Omega)=(\im\Omega+A^*)H_2(\Omega)/H_1(\Omega)$, whose magnitude and phase
are constant within our model. The horizontal dashed
lines indicate $|C|$ in (e) and $\arg C$ in (f), with $C$ the constant of
Eq.~(\ref{eq:ratio}). In all panels, the vertical dashed lines indicate the
band edges at $\pm W_{\rm RC}$.}
\label{fig:tomography}
\end{figure}

Figure~\ref{fig:tomography} shows the complete reconstruction from a single
simulated time trace without added measurement noise. Figures~\ref{fig:tomography}(a) and \ref{fig:tomography}(b) show the direct and conjugate cross-spectra on the right-hand
side of Eq.~(\ref{eq:normaleqs}), obtained by correlating the response $\hat{v}$ with
the direct and conjugate modulation components. Specifically, the cross-spectra are estimated by Welch's method,
\begin{align}
S_{vg}(\Omega)&=\frac{dt}{N_{\rm seg}L}\sum_{k=1}^{N_{\rm seg}}
\hat v_k(\Omega)\widehat{\delta g}_k(\Omega)^*
\simeq\frac{dt}{L}\left\langle\hat v(\Omega)\widehat{\delta g}(\Omega)^*\right\rangle\,,
\label{jmSvg}\\
S_{vw}(\Omega)&=\frac{dt}{N_{\rm seg}L}\sum_{k=1}^{N_{\rm seg}}
\hat v_k(\Omega)\widehat{\delta g}_k(-\Omega)
\simeq\frac{dt}{L}\left\langle\hat v(\Omega)\widehat{\delta g}(-\Omega)\right\rangle\,,
\label{jmSvw}
\end{align}
where $\hat v_k$ and $\widehat{\delta g}_k$ are the windowed discrete Fourier
transforms of the $k$-th of $N_{\rm seg}=2046$ overlapping segments of length
$L=4096$ (50\% overlap, Hann window), and $dt=1/(64R_{\rm sym})$ is the
sampling interval, corresponding to an oversampling factor of 64. The subscript $w$ refers to the conjugate modulation component
$\hat w(\Omega)=\widehat{\delta g}(-\Omega)^*$. Solving the
normal equations yields the direct and conjugate response channels shown in
Figs.~\ref{fig:tomography}(c) and \ref{fig:tomography}(d). Both agree with the analytic expressions in
Eq.~(\ref{eq:H1H2}) across the fitted band. The phase of $H_2$ differs only by
a constant set by the drive phase reference [Eq.~(\ref{eq:drivegauge})], which
does not affect the extraction. Figures~\ref{fig:tomography}(e) and \ref{fig:tomography}(f) show the ratio
\begin{equation}
\xi(\Omega)
=
\big(\im\Omega+A^*\big)
\frac{H_2(\Omega)}{H_1(\Omega)}\,.
\end{equation}
Its magnitude and phase remain constant across the fitted band, with magnitude
variations of about $0.1\%$. This confirms both the extracted value
of $A^*$ and the validity of the single-mode widely linear model [Eq.~(\ref{eq:ratio})].

The cross-spectral reconstruction and the fit, which requires no phase
calibration, recover both nonlinear coefficients from a single QPSK-modulated
measurement: for the record of Fig.~\ref{fig:tomography}, the extracted values
of $\alpha$ and $\eta$ agree with their input values to $0.1\%$ and $1.8\%$,
respectively. In the following, we examine the robustness and the limitations
of our method.

\subsection{Robustness and limitations}
\label{sec:robust}

\subsubsection{Carrier frequency detuning, probe depth, and signal-to-noise ratio.}
\label{sec:robustness_A}

\begin{figure}[t]
\centering
\includegraphics{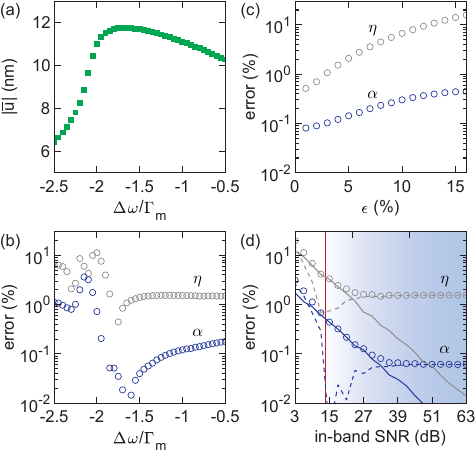}
\caption{Robustness of the extraction. (a) Steady-state response amplitude
$|\bar u|$ as a function of carrier detuning $\Delta\omega/\Gamma_m$ at fixed
drive amplitude $g_0=2.6\times10^{-2}~\mathrm{m\,s^{-1}}$. (b) Noiseless
extraction error for the nonlinear damping coefficient $\eta$ (gray circles)
and the Duffing coefficient $\alpha$ (blue circles) as a function of detuning.
Both errors peak near $\Delta\omega\simeq-2.1\,\Gamma_m$, where $|\bar u|$
varies most steeply with detuning. (c) Noiseless extraction error as a function
of probe depth $\epsilon$. (d) Extraction error versus in-band SNR, the ratio
of signal power to detector noise power within the occupied band. The error is
decomposed into a bias (dashed lines) and a statistical scatter (solid lines)
for $\eta$ (gray) and $\alpha$ (blue). As the SNR increases, the scatter
averages away while the bias approaches an SNR-independent floor set by the
finite probe depth ($\simeq1.5\%$ for $\eta$ at $\epsilon=0.04$). The vertical
line marks the operating point, at an in-band SNR of $\simeq13.5$~dB. The shaded
area, above $\simeq23$~dB, is not experimentally accessible with the considered
detector and probe depth. Each symbol stream contains $N_{\rm sym}=2^{16}$
symbols; the plotted errors are medians over $N_{\rm real}=15$ independent
realizations in (b) and (c), and $N_{\rm real}=200$ in (d). In (d), the
realizations differ only in the detector noise, so the scatter reflects
detector noise and the high-SNR limit is the bias for a single symbol stream.}
\label{fig:robustness}
\end{figure}

To characterize the extraction statistically, we repeat it for $N_{\rm real}$
independent realizations of the random symbol stream in the noiseless case,
and, when detector noise is included, for $N_{\rm real}$ independent noise
realizations added to the response to a fixed symbol stream. Each symbol stream
contains $N_{\rm sym}=2^{16}$ symbols. From the resulting distributions of the
estimates $\alpha_{\rm fit}$ and $\eta_{\rm fit}$, we define two quantities for
each coefficient. Histograms of these distributions at the operating point, in
the noiseless case and at the operating SNR, are shown in
Appendix~B. The bias is the systematic offset of the median estimate from the true coefficient. For the nonlinear damping parameter, the latter reads $|\mathrm{median}(\eta_{\rm fit})/\eta - 1|$; it is reproducible and does not average away. The scatter is the spread of the estimates about their median, $1.4826\times\mathrm{MAD}(\eta_{\rm fit})/\eta$, where $\mathrm{MAD}$ denotes the median absolute deviation and the factor $1.4826$ makes it equal to the standard deviation for normally distributed estimates \cite{Rousseeuw1993}. The scatter reflects random realization-to-realization variability and decreases as $N_{\rm real}$ is increased. The total error is $[\mathrm{bias}^2 + \mathrm{scatter}^2]^{1/2}$. Figure~\ref{fig:robustness} shows the dependence of the extraction error on the carrier frequency detuning, the probe depth, and the signal-to-noise ratio. We use the fixed drive amplitude $g_0 = 2.6\times10^{-2}~\rm{m\,s^{-1}}$ throughout.

\emph{Carrier frequency detuning.} Figure~\ref{fig:robustness}(a) shows the
steady-state amplitude $|\bar u|$ and Fig.~\ref{fig:robustness}(b) the
noiseless extraction error, both as the carrier frequency detuning is swept at
fixed drive. The steady-state amplitude rises to a maximum near
$\Delta\omega\simeq-1.7\Gamma_m$. Both errors follow the slope of
$|\bar u|(\Delta\omega)$ and peak near $\Delta\omega\simeq-2.1\Gamma_m$, at
$\sim11\%$ for $\eta$ and $\sim3.6\%$ for $\alpha$, where $|\bar u|$ varies
most steeply with detuning and small changes in the working point most
strongly distort the reconstructed ratio $H_2/H_1$. Away from this flank, the
extraction is well conditioned: at the operating point
$\Delta\omega=-\Gamma_m$, the errors are $0.12\%$ for $\alpha$ and $1.5\%$ for
$\eta$. These are medians over symbol streams; the single record of
Fig.~\ref{fig:tomography}, with errors of $0.1\%$ and $1.8\%$, lies within the
spread between realizations. The $\eta$ error also exhibits a sharp minimum
near $\Delta\omega\simeq-1.8\Gamma_m$, where its systematic bias changes
sign; this is a parameter-dependent cancellation, not a preferred operating
point.

\emph{Probe depth.} Figure~\ref{fig:robustness}(c) shows the error as the modulation depth $\epsilon$ is increased. Both estimates degrade as the weak-probe linearization in Eq.~(\ref{eq:linearized}) becomes less accurate, with the $\eta$ error growing faster with $\epsilon$. At the operating depth $\epsilon=0.04$, the errors are $0.1\%$ for $\alpha$ and $1.5\%$ for $\eta$, consistent with the detuning results. Larger depths lower the noise floor but increase this systematic bias.

\emph{Signal-to-noise ratio.} We characterize the detector noise by the
in-band signal-to-noise ratio, $\mathrm{SNR}=\langle|v|^2\rangle/P_n$, the
ratio of the power of the response fluctuation to the detector noise power
$P_n$ within the occupied band $|\Omega|/2\pi<W_{\rm RC}$. The operating value,
$\mathrm{SNR}\simeq13.5~\mathrm{dB}$, is derived from the detection parameters
in Sec.~\ref{sec:detection}. Figure~\ref{fig:robustness}(d) separates the two
error contributions as a function of the in-band SNR. The scatter falls
monotonically as the detector noise decreases. The bias first decreases,
passes through a minimum near the operating point, where the noise-induced
bias partly cancels the systematic one (see Appendix~B),
and then saturates at an SNR-independent floor set by the probe depth
[$\simeq1.5\%$ for $\eta$ and $\simeq0.06\%$ for $\alpha$ at $\epsilon=0.04$,
consistent, within the spread between symbol streams, with
Figs.~\ref{fig:robustness}(b) and \ref{fig:robustness}(c)]. At the operating
$\mathrm{SNR}\simeq13.5~\mathrm{dB}$, the error is dominated by the scatter.
The extraction is therefore limited by detector noise, and averaging reduces
the error. Above $\simeq23~\mathrm{dB}$, the bias exceeds the scatter, and the
bias floor is reached near $28~\mathrm{dB}$, beyond which further noise
reduction no longer improves the extraction.

Across all three dependences, the nonlinear damping coefficient $\eta$ is extracted less robustly than the Duffing coefficient $\alpha$. This reflects their relative sizes at the working point: the parameter $\lambda r =1.5\Gamma_m$, which determines $\alpha$ through the imaginary part of $A^*$, is about seven times larger than the nonlinear damping rate $\Gamma_{\rm nl} r \simeq 0.2\Gamma_m$, which determines $\eta$ through the real part of $A^*$. The smaller quantity $\eta$ is therefore more sensitive to the carrier frequency detuning, probe depth, and detector noise.

\subsubsection{Detection chain}
\label{sec:detection}
We now consider the detection chain and the noise floor that ultimately limits
the extraction. For the detection scheme of Ref.~\cite{Zhang2025}, the
vibrations are transduced into a voltage by a photodetector with a transduction
factor $\Lambda = 2.183\times10^6~\mathrm{V\,m^{-1}}$, and the single-sided power
spectral density of the voltage noise at the detector output is
$S_{\rm det}=1.4\times10^{-13}~\mathrm{V^2\,Hz^{-1}}$ (referred to $50~\Omega$). This
corresponds to a displacement noise floor
$S_{\rm det}^{1/2}/\Lambda\simeq0.17~\mathrm{pm\,Hz^{-1/2}}$, flat across the probe
band, which sets the in-band SNR introduced in Sec.~\ref{sec:robustness_A}. In
the convention $z=u\,e^{\im\omega_d t}+{\rm c.c.}$, the complex envelope carries
a noise density $S_{\rm det}/(2\Lambda^2)$ at both positive and negative baseband
frequencies, so the in-band noise power is
$S_{\rm det}W_{\rm RC}/\Lambda^2\simeq8.9\times10^{-21}~\mathrm{m^2}$. With
$\langle|v|^2\rangle^{1/2}\simeq0.45~\mathrm{nm}$ at the operating point, this
gives $\mathrm{SNR}\simeq13.5~\mathrm{dB}$.

The fundamental limit is set instead by the thermomechanical motion of the
resonator, whose single-sided displacement spectral density on resonance at temperature $T_0$ is
$S_{zz}^{\rm th}=4k_BT_0Q_m/(m_{\rm eff}\omega_m^3)$. At $T_0=300~\mathrm{K}$, this
gives $(S_{zz}^{\rm th})^{1/2}\simeq0.043~\mathrm{pm\,Hz^{-1/2}}$. Even at its
peak, the thermomechanical noise thus lies about $12~\mathrm{dB}$ below the
detector floor, so the detector noise dominates across the entire probe band
and the measurement is detector-limited. A quieter detector, with a larger
transduction factor $\Lambda$ or a lower $S_{\rm det}$, could therefore improve the
SNR by up to about $12~\mathrm{dB}$ before the thermomechanical floor is
reached. The amplifier that follows the detector does not change this estimate:
the detector noise corresponds to an equivalent noise temperature
$S_{\rm det}/(4k_B\times50~\Omega)\sim5\times10^7~\mathrm{K}$, far above the noise
temperature of about $75~\mathrm{K}$ of an amplifier with a noise figure of
$1~\mathrm{dB}$. The detection chain is therefore limited by the photodetector
itself.

\subsubsection{Measurement time}

An important practical advantage of our method is the short measurement time. Both coefficients $\alpha$ and $\eta$ are extracted from a single measurement of $N_{\rm sym}=2^{16}$ symbols at a symbol rate $R_{\rm sym} \simeq 450~\mathrm{kHz}$, corresponding to an acquisition of only $\simeq 150~\mathrm{ms}$. This is three to four orders of magnitude shorter than the drift timescales of $10^2$ to $10^3$~s characteristic of gate-induced membrane sliding \cite{Ying2022}, charge redistribution in the gate dielectric of two-dimensional resonators \cite{Chen2026}, and viscoelastic responses in 2-D heterostructures \cite{Zeng2025}, so the device is effectively stationary over the measurement and is characterized at a reasonably fixed operating point. The acquisition is also far shorter than the minutes required to record a family of driven response curves at several drive powers, and it is a single continuous measurement, with no stepping of the drive and no settling time between operating points. Because the extraction is performed offline on the acquired record, only this $\simeq 150~\mathrm{ms}$ acquisition needs to be fast compared to the drift. The sampling requirements are modest. The extraction operates on the baseband complex envelope $v(t)$, obtained by two-quadrature demodulation of the detector output at the carrier frequency. At an oversampling factor of $64$ this envelope contains $\simeq 4\times10^6$ samples at $\simeq 29\times10^6$ samples per second. The carrier itself ($\omega_d/2\pi \simeq 56~\mathrm{MHz}$) is removed in the demodulation and does not need to be digitized.

\subsubsection{Operating recommendations}

These results suggest a few operating principles. The carrier frequency
detuning should be chosen away from the steep flank of the response curve
[Figs.~\ref{fig:robustness}(a) and \ref{fig:robustness}(b)], where the
reconstruction is poorly conditioned; a detuning $\simeq-\Gamma_m$ is a good
compromise. The modulation depth should be kept within the weak-probe regime
(a few percent): smaller values reduce the systematic bias but weaken the
signal, while larger values raise the bias faster for $\eta$ than for
$\alpha$. At our operating point, the extraction is scatter-limited rather
than bias-limited, so averaging directly reduces the error: combining about
six records of $\simeq150~\mathrm{ms}$ each, less than a second in total,
brings the scatter from $\simeq3.7\%$ down to the systematic bias floor of
$\simeq1.5\%$. Beyond that, the error is set by the floor, which cannot be reduced by averaging. Lowering the floor requires a smaller probe depth. A quieter detector
makes this possible without loss of SNR: since the SNR scales as $\epsilon^2$ in the weak-probe regime, and the detector floor lies about $12~\mathrm{dB}$ above the thermomechanical
limit, a detector improved by up to $12~\mathrm{dB}$ would allow $\epsilon$ to
be reduced to about $1\%$, where the bias floor of $\eta$ falls to
$\simeq0.5\%$ [Fig.~\ref{fig:robustness}(c)]. The nonlinear
damping coefficient $\eta$, being the smaller contribution to the response, is
in all cases the more demanding of the two to extract.

\section{Discussion and outlook}
\label{sec:discussion}

We studied the sensitivity of a driven nonlinear resonator to the circularity of a complex modulation. In Part~I we showed that the nonlinear response encodes statistical properties of the modulation beyond its ordinary power spectrum, but that the response power spectrum reads only the higher-order modulus statistics, not the modulation’s circularity. In Part~II, we employed a circular probe to make the direct and conjugate channels statistically orthogonal, allowing us to reconstruct them from a single time trace. In turn, this reconstruction yielded the Duffing and nonlinear damping coefficients, $\alpha$ and $\eta$. In comparison with the technique of fitting families of single-tone response curves, our method determines both coefficients from a single acquisition about a fixed driven state. It therefore avoids sweeping repeatedly through the bistable response, which could trigger jump events that would complicate the coefficient extraction. Because each acquisition is short, the extraction can be repeated at selected working-point amplitudes to map the amplitude dependence of the nonlinear damping without recording a complete nonlinear response curve at each amplitude. Such measurements could help distinguish between competing microscopic mechanisms of dissipation.

Furthermore, the measurement of the conjugate coupling $c$ may characterize the anisotropic fluctuation dynamics about the working point. In particular, $c$ contains the information that governs the relative damping and rotation of the two fluctuation quadratures, so it is directly relevant to response-based squeezing spectroscopy~\cite{Ochs2021a,Ochs2021b}. The present reconstruction extends this idea to regimes in which the signal and idler features are not spectrally resolved.

The analysis assumes that the resonator is well described by the single-mode cubic Duffing--van der Pol model. Higher-order conservative or dissipative nonlinearities, modal coupling, or nonstationary dynamics would modify the frequency dependence of the reconstructed channels, appearing as a loss of flatness in $\xi(\Omega)$. Therefore, this diagnostic can be used not only to validate the extraction but also to test the adequacy of the underlying nonlinear model.

Several research directions follow naturally. The widely linear reconstruction can be generalized to coupled mechanical modes, where nonlinear damping and intermode energy transfer often arise from mode coupling \cite{Mahboob2015,Singh2016,Guettinger2017,Dong2018,Keskekler2021,Catalini2021}. A multimode version would replace the two channels $H_1$ and $H_2$ by direct and conjugate responses in a matrix form, and could separate intrinsic nonlinear damping from coupling-mediated dissipation. A further direction is the crossover beyond the weak modulation regime. As the probe depth approaches the threshold for bifurcation crossing, the widely linear description must give way to branch-switching dynamics. The breakdown of the flatness of $\xi(\Omega)$ could then provide a quantitative frequency-domain marker of the transition from local fluctuations about one driven state to the strong two-tone trajectories studied in Refs.~\cite{Houri2019,Catalini2025}. In each of these directions, the circular probe offers direct, single-acquisition access to the nonlinear dynamics about a driven state.

\section*{Data availability}
The data that support the findings of this article are openly available \cite{zenodo}.

\section*{Appendix A: Widely linear response and the channels $H_1$ and $H_2$}

Here we derive the widely linear response in
Eq.~(\ref{eq:WLresponse}) and the channels $H_1$ and $H_2$ in
Eq.~(\ref{eq:H1H2}) from the linearized slow-flow equation
Eq.~(\ref{eq:linearized}). Because $v$ couples to $v^*$, the response at
$+\Omega$ is coupled to the complex-conjugated response at $-\Omega$. The two
mirror-frequency components must therefore be solved simultaneously through a
$2\times2$ linear system.

We choose the following Fourier-transform convention:
\begin{equation}
\hat f(\Omega)
=
\int_{-\infty}^{\infty}
f(t)e^{-\im\Omega t}dt\,,
\quad
f(t)
=
\frac{1}{2\pi}
\int_{-\infty}^{\infty}
\hat f(\Omega)e^{\im\Omega t}d\Omega\,,
\label{eq:WL_convention}
\end{equation}
so that $\dot f(t)\longrightarrow \im\Omega\hat f(\Omega)$. Under the same convention,
\begin{align}
f^*(t)
&=
\frac{1}{2\pi}
\int_{-\infty}^{\infty}
\hat f(\Omega')^*e^{-\im\Omega't}d\Omega'
\nonumber\\
&=
\frac{1}{2\pi}
\int_{-\infty}^{\infty}
\hat f(-\Omega)^*e^{\im\Omega t}d\Omega\,,
\end{align}
and therefore
\begin{equation}
\widehat{f^*}(\Omega)
=
\hat f(-\Omega)^*\,.
\label{eq:WL_conj}
\end{equation}

Applying Eq.~(\ref{eq:WL_convention}) to
\[
\dot v=-Av-cv^*-\im\delta g
\]
and using Eq.~(\ref{eq:WL_conj}) gives
\begin{equation}
(\im\Omega+A)\hat v(\Omega)
+
c\hat v(-\Omega)^*
=
-\im\widehat{\delta g}(\Omega)\,.
\label{eq:WL_plus}
\end{equation}
A second relation is obtained by expressing Eq.~(\ref{eq:WL_plus}) at $-\Omega$ and taking the complex conjugate:
\begin{equation}
c^*\hat v(\Omega)
+
(\im\Omega+A^*)\hat v(-\Omega)^*
=
\im\widehat{\delta g}(-\Omega)^*\,.
\label{eq:WL_minus}
\end{equation}

Equations~(\ref{eq:WL_plus}) and (\ref{eq:WL_minus}) can be written as
\begin{equation}
\begin{bmatrix}
\im\Omega+A & c\\
c^* & \im\Omega+A^*
\end{bmatrix}
\begin{bmatrix}
\hat v(\Omega)\\
\hat v(-\Omega)^*
\end{bmatrix}
=
\begin{bmatrix}
-\im\widehat{\delta g}(\Omega)\\[2pt]
\phantom{-}\im\widehat{\delta g}(-\Omega)^*
\end{bmatrix}.
\label{eq:WL_matrix}
\end{equation}
Its determinant is
\begin{equation}
D(\Omega)
=
(\im\Omega+A)(\im\Omega+A^*)-|c|^2\,.
\label{eq:WL_D}
\end{equation}
Inverting the $2\times2$ matrix yields
\begin{align}
\hat v(\Omega)
&=
\frac{
-\im(\im\Omega+A^*)\widehat{\delta g}(\Omega)
-\im c\widehat{\delta g}(-\Omega)^*
}{
D(\Omega)
}
\nonumber\\
&=
H_1(\Omega)\widehat{\delta g}(\Omega)
+
H_2(\Omega)\widehat{\delta g}(-\Omega)^*\,,
\label{eq:WL_derived}
\end{align}
with
\begin{equation}
H_1(\Omega)
=
\frac{-\im(\im\Omega+A^*)}{D(\Omega)}\,,
\quad
H_2(\Omega)
=
\frac{-\im c}{D(\Omega)}\,.
\label{eq:WL_kernels_app}
\end{equation}
These are the widely linear response and the two channels described by Eqs.~(\ref{eq:WLresponse}) and (\ref{eq:H1H2}).

\section*{Appendix B: Distributions of the extracted coefficients}

The bias and scatter shown in Fig.~\ref{fig:robustness} summarize the
distributions of the estimates $\alpha_{\rm fit}$ and $\eta_{\rm fit}$ obtained
from independent realizations of the extraction. To show these distributions
directly, we repeat the extraction for $N_{\rm real}=200$ realizations of the
QPSK symbol stream, each of $N_{\rm sym}=2^{16}$ symbols, at the operating
point of Sec.~\ref{sec:validation} ($\Delta\omega=-\Gamma_m$,
$\lambda r=1.5\,\Gamma_m$, $\epsilon=0.04$). Each realization is analyzed
without detector noise and with complex white noise added to $v(t)$ at the
operating in-band SNR of $13.5~\mathrm{dB}$.

\begin{figure}[b]
\centering
\includegraphics{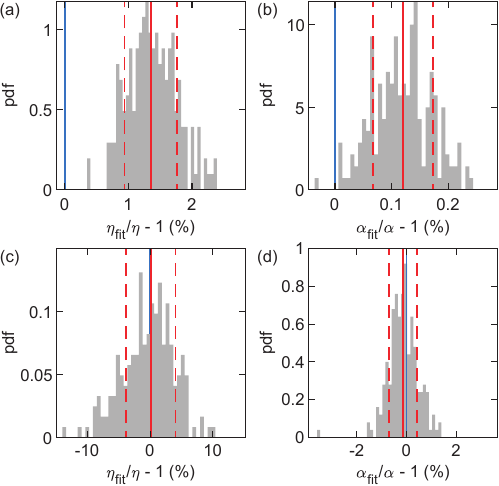}
\caption{Distributions of the relative errors of the extracted coefficients
over $N_{\rm real}=200$ realizations of the QPSK symbol stream
($N_{\rm sym}=2^{16}$, $\epsilon=0.04$) at the operating point. (a,b) Without
detector noise. (c,d) At an in-band SNR of $13.5~\mathrm{dB}$. Left:
$\eta_{\rm fit}/\eta-1$; right: $\alpha_{\rm fit}/\alpha-1$. Blue lines mark
the true values; red solid and dashed lines mark the median and the median
$\pm$ the scatter ($1.4826\times$ the median absolute deviation).}
\label{fig:distributions}
\end{figure}

Figure~\ref{fig:distributions} shows the resulting distributions of the
relative errors. Without noise [Figs.~\ref{fig:distributions}(a) and \ref{fig:distributions}(b)], the distributions are
narrow and centered away from zero: the medians, $+1.35\%$ for $\eta$ and
$+0.12\%$ for $\alpha$, give the systematic bias floor, while the small
scatter, $0.41\%$ and $0.05\%$, reflects only the variation between symbol
streams. At $13.5~\mathrm{dB}$ [Figs.~\ref{fig:distributions}(c) and \ref{fig:distributions}(d)], detector noise broadens
both distributions, to a scatter of $3.9\%$ for $\eta$ and $0.56\%$ for
$\alpha$, while their medians, $+0.11\%$ and $-0.14\%$, lie close to zero. This
results from a partial cancellation between the systematic bias of the noiseless
case and a noise-induced bias of opposite sign, which decreases with increasing
SNR or averaging.

\end{document}